\documentclass[reprint, superscriptaddress]{revtex4-2}

\usepackage{amssymb,amsmath,amsthm}
\usepackage{graphicx}
\usepackage{xcolor}
\usepackage{bm,bbm}

\usepackage[bookmarks=false]{hyperref}
\hypersetup{
  colorlinks=true,
  citecolor=blue,
  linkcolor=red,
  urlcolor=blue,
  pdfstartview=FitH,
  bookmarksopen=true
  }

\usepackage{subfigure}
\usepackage{dsfont}

\DeclareMathAlphabet{\vecfont}{OT1}{cmr}{bx}{it}
\DeclareMathAlphabet{\dyadfont}{OT1}{cmss}{bx}{n}

\DeclareMathAlphabet{\vecfont}{OT1}{cmr}{bx}{it}
\DeclareMathAlphabet{\dyadfont}{OT1}{cmss}{bx}{n}

\newtheoremstyle{note}
  {\topsep/2}              	% ABOVE SPACE
  {\topsep/2}            	% BELOW SPACE
  {}                        % BODY FONT
  {\parindent}             	% INDENT (empty value is the same as 0pt)
  {\itshape}                % HEAD FONT
  {.---}                    % HEAD PUNCTUATION
  {0pt}                     % HEAD SPACE
  {\thmname{#1}\thmnumber{ \itshape#2}\thmnote{ (#3)}} % CUSTOM-HEAD-SPEC

\theoremstyle{definition}

\theoremstyle{remark}

\begin{document}

\title{Efficient property learning via continuous-variable quantum reservoirs}

\author{Junjie Yi}
\affiliation{Key Laboratory of Advanced Optoelectronic Quantum Architecture and Measurement (MOE), School of Physics, Beijing Institute of Technology, Beijing 100081, China}

\author{Yinfei Li}
\affiliation{Key Laboratory of Advanced Optoelectronic Quantum Architecture and Measurement (MOE), School of Physics, Beijing Institute of Technology, Beijing 100081, China}

\author{Sanjib Ghosh}
\email{sanjibghosh@cuhk.edu.cn}
\affiliation{School of Science and Engineering, The Chinese University of Hong Kong (Shenzhen), Longgang, Shenzhen, Guangdong, 518172, P.R. China}

\author{Jiangwei Shang}
\email{jiangwei.shang@bit.edu.cn}
\affiliation{Key Laboratory of Advanced Optoelectronic Quantum Architecture and Measurement (MOE), School of Physics, Beijing Institute of Technology, Beijing 100081, China}

\date{\today}

\begin{abstract}
Quantum reservoir computing (QRC), as an extension of reservoir computing to the quantum regime, provides a promising machine learning paradigm for complex learning tasks due to its simple training procedure and flexible physical implementation. 
In this work, we propose an efficient continuous-variable quantum reservoir framework, in which the inputs interact with a continuous-variable reservoir and the measurement data are used as features for linear regression. 
Specifically, the framework is applied to estimate expectation values of local and global observables, as well as to identify entanglement witnesses for multipartite states. 
The influence of different internal connection structures within the reservoir on task performance is systematically investigated. 
The results indicate that reservoirs with more complex internal connections exhibit enhanced learning capability. 
Furthermore, the predictive performance of the proposed framework is evaluated in a time-series prediction task, demonstrating its versatility beyond quantum property learning. 
Overall, these results demonstrate that the continuous-variable quantum reservoir framework enables efficient property learning, and its performance can be further improved through appropriate optimization of the internal connections, measurement strategies, and input protocols.
\end{abstract}
\maketitle

%%%%%%
\section{Introduction}
\label{sec:Introduction}
Quantum property learning, which involves learning the properties of a quantum system from measurement data, is a fundamental task in quantum information science.
However, many learning tasks remain highly resource-consuming due to the exponential growth of the Hilbert space with the system size. 
Conventional quantum tomography requires the complete reconstruction of the target state or process, which becomes significantly expensive for large-scale quantum systems~\cite{PhysRevA.55.R1561}. 
More recently, shadow-based approaches have provided a more resource-efficient alternative by estimating desired properties without full reconstruction~\cite{huangPredictingManyProperties2020}. 
Nevertheless, developing flexible frameworks for direct quantum property learning remains an important direction.

Recent research has explored the application of quantum reservoir computing (QRC) to various tasks, including quantum state tomography~\cite{Krisnanda_2025, 9153954}, quantum process tomography~\cite{PhysRevLett.132.160802}, quantum property estimation~\cite{Li_2024, zia2025, PhysRevResearch.3.013077}, and quantum state preparation~\cite{PhysRevLett.123.260404}. 
These studies demonstrate that QRC can serve as a versatile tool for quantum property learning, where the complex dynamics of a quantum reservoir provide an effective feature map for extracting information from measurement data. 
In this sense, QRC is not merely a quantum extension of a classical machine learning model, but also a promising framework for such quantum information learning tasks. 

The origin of QRC can be traced back to classical reservoir computing, which is a machine learning framework derived from recurrent neural networks~\cite{LUKOSEVICIUS2009127}. 
Instead of training all recurrent weights, reservoir computing employs a fixed, randomly initialized reservoir and only optimizes the output layer, typically through simple linear regression, thereby reducing the difficulty of training recurrent neural networks. 
This feature greatly reduces the training complexity compared to fully trainable quantum neural networks, whose optimization may suffer from gradient instability, local minima, and barren plateaus when the number of trainable parameters increases~\cite{mccleanBarrenPlateausQuantum2018}. 
In QRC, the reservoir is composed of a quantum system, and the input information is mapped into a high-dimensional Hilbert space through quantum dynamics. 
Leveraging the exponential dimensionality of the Hilbert space, QRC can generate nonlinear features with relatively few quantum nodes, making it particularly suitable for learning and extracting properties of quantum states and processes~\cite{Mujal_2021_2, Innocenti2023}.

Beyond quantum property learning, QRC has also been widely explored for temporal information processing. 
A major line of work focuses on chaotic dynamics forecasting, showing that quantum reservoirs can predict nonlinear dynamical systems with competitive performance~\cite{PhysRevResearch.6.043183, Steinegger2025, Ahmed2025, wudarski2024}. 
Other studies have investigated more physically motivated reservoirs and platform-specific implementations, including natural quantum reservoirs and scalable photonic architectures for real-time information processing~\cite{Suzuki_2022, PhysRevApplied.20.014051}.
In addition, specific quantum resources and hybrid architectures, such as squeezing and deep hybrid classical-quantum reservoirs, have been proposed to enhance time-series processing and memory retrieval~\cite{Garcia-Beni:24, Nokkala_2024}.
Recent works have further examined how different measurement strategies and feedback mechanisms affect the memory and computational capability of QRC, including weak and projective measurements~\cite{monomi2025, Mujal2023}, quantum backaction~\cite{franceschetto2024}, mid-circuit measurements, and feedback-driven reservoir dynamics~\cite{murauer2025, PRXQuantum.5.040325}.

Existing QRC frameworks primarily focus on discrete-variable systems with the reservoir being composed of qubits, whereas the potential of continuous-variable systems remains insufficiently explored. 
In this work, we propose an efficient framework for property learning via continuous-variable quantum reservoirs, which can be applied to both quantum property learning and classical time-series prediction. 
The continuous-variable system here provides a larger Hilbert space, enabling improved learning of properties of the input state or data. 
It should be noted that although the system is continuous-variable, the input quantum state, which may encode input classical data, remains in the form of qubits, since qubits offer the advantage of easy preparation. 
We show that the proposed framework accurately learns both local and global observables, and can also learn entanglement witnesses. 
We further examine how the reservoir connectivity affects the estimation performance. 
In addition, the framework successfully performs time-series prediction, demonstrating its applicability to both quantum and classical property learning tasks.

The rest of the paper is organized as follows.
Details of the proposed framework are presented in Sec.~\ref{sec:Quantum Reservoir Formalism}. 
Taking into account different internal connection modes of the reservoir, the results of quantum property learning are shown in Secs.~\ref{sec:Estimation of local and global observables} and \ref{sec:Entanglement witnesses}. 
In Sec.~\ref{sec:Time-Series Prediction}, we illustrate the performance of the proposed framework in the time-series prediction task involving classical data. 
The summary and outlook are discussed in Sec.~\ref{sec:Summary}.

\begin{figure}[t]
    \centering
    \includegraphics[width=\linewidth]{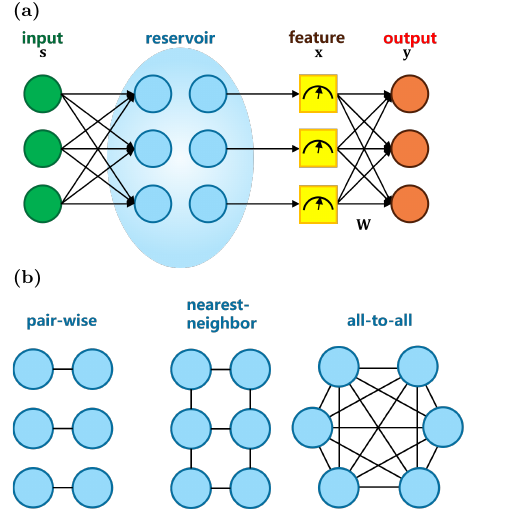}
    \caption{
        \textbf{(a)} Flowchart of the continuous-variable quantum reservoir computing framework. 
        For classical inputs, the input data $\{s^{(k)}\}$ are encoded into quantum input states and injected into the quantum reservoir. 
        For quantum inputs, the input states $\{\rho^{(k)}\}$ are directly fed into the reservoir without additional encoding. 
        The reservoir then evolves according to its internal dynamics, during which the input information is mapped into a high-dimensional Hilbert space. 
        After evolution, measurements of the reservoir yield the features $\{x_i^{(k)}\}$. Linear regression using the target outputs $\{y_{j,\mathrm{tar}}^{(k)}\}$ then determines the weight matrix $\mathbf{W}$. 
        \textbf{(b)} Schematic diagrams of three internal connectivity configurations of the reservoir: pairwise, nearest-neighbor, and all-to-all connections.
        }
    \label{fig:FlowchartAndConnections}
\end{figure}
%

%%%%%%
\section{Quantum Reservoir Formalism}
\label{sec:Quantum Reservoir Formalism}
In this section, we introduce the framework for quantum property learning via continuous-variable quantum reservoirs, which aims to characterize the physical properties of the input quantum states. 

The formalism begins with a brief overview of the fundamental machine learning framework. 
Given a labeled dataset ${\mathcal{D} = \{(\mathbf{x}^{(k)},\mathbf{y}_\text{tar}^{(k)})\}^N_{k=1}}$, where $N$ is the size of the dataset, the $k$th input ${\mathbf{x}^{(k)} \in \mathbb{R}^{d_\text{in}}}$ is associated with the $k$th target output ${\mathbf{y}_\text{tar}^{(k)} \in \mathbb{R}^{d_\text{out}}}$, and the goal of machine learning is to construct a model ${\mathbb{R}^{d_\text{in}} \to \mathbb{R}^{d_\text{out}}}$ that can predict the output $\mathbf{y}$ corresponding to previously unseen inputs $\mathbf{x}$. 
A widely adopted and conceptually straightforward model is linear regression, which assumes that the output $\mathbf{y}$ is a linear combination of the input $\mathbf{x}$. 
The $j$th component of the output $\mathbf{y}^{(k)}$ is given by
\begin{equation}
    \label{eq:readout}
    y^{(k)}_j(\mathbf{x}^{(k)}) = \sum_{i=1}^{d_\text{in}} W_{ij} x^{(k)}_i + W_{0,j} = \sum_{i=0}^{d_\text{in}} W_{ij} x^{(k)}_i\,,
\end{equation}
where ${x_0 = 1}$ accounts for the bias, and ${\mathbf{W} \in \mathbb{R}^{(d_\text{in}+1) \times d_\text{out}}}$ denotes the weight matrix, which in most cases is a ${(d_\text{in}+1) \times 1}$ vector as the output dimension $d_\text{out}$ is often set to $1$ for simplicity. 
The learning process aims to optimize the weights $\mathbf{W}$ so that the model predictions $\{\mathbf{y}^{(k)}_\text{out}\}$ for the inputs $\{\mathbf{x}^{(k)}\}$ approximate the target outputs $\{\mathbf{y}^{(k)}_\text{tar}\}$ as closely as possible. 
This is typically achieved by minimizing the mean squared error (MSE), which leads to the following optimization problem: 
\begin{equation}
    \label{eq:least_squares}
    \min_{\mathbf{W}} \sum_{k=1}^{N} \sum_{j=1}^{d_\text{out}} \left( \sum_{i=0}^{d_\text{in}} W_{ij} x^{(k)}_i - y_{j,\mathrm{tar}}^{(k)} \right)^2\!.
\end{equation}
The output process can be expressed in matrix form as
\begin{equation}
    \label{eq:linear_regression}
\mathbf{Y}=\mathbf{X}\mathbf{W}\,,
\end{equation}
where ${\mathbf{X} \in \mathbb{R}^{N \times (d_\text{in}+1)}}$ is the input data matrix, and ${\mathbf{Y} \in \mathbb{R}^{N \times d_\text{out}}}$ is the output data matrix. 
In the training process to obtain $\mathbf{W}$, there is a solution 
\begin{equation}
    \label{eq:ridge_regression}
    \mathbf{W} = 
    (\mathbf{X}^{\mathsf T}\mathbf{X}+\beta\mathbb{I})^{-1} 
    \mathbf{X}^{\mathsf T}\mathbf{Y}_{\mathrm{tar}}\,, 
\end{equation}
where ridge regression with regularization coefficient $\beta$ is applied to mitigate overfitting. 

Returning to quantum reservoir computing, the essential nonlinearity required for machine learning is introduced through the temporal evolution of the reservoir dynamics.
We propose a protocol for continuous-variable quantum reservoirs, with the corresponding flowchart shown in Fig.~\ref{fig:FlowchartAndConnections}. 
The first step is to feed the input data $\{\mathbf{s}^{(k)}\}$ into the reservoir, which is directly the input state $\rho^{(k)}$ itself in quantum property learning. 
One of the input methods is to replace the state of a reservoir subsystem with the input state. 
Taking a single-qubit input state $\rho^{(k)}$ as an example, this replacement is implemented by the following operation 
\begin{equation}
    \rho'^{(k)}=\rho^{(k)}\otimes\mathrm{Tr}_1[\rho]\,,
\end{equation}
where $\mathrm{Tr}_1[\cdot]$ denotes the partial trace over the replaced subsystem. 
Throughout this work, the input method is realized by cascaded coupling, in which the coupling between the input and the reservoir is only allowed at preset moments to eliminate any feedback from the reservoir to the input modes.

\begin{figure*}[t]
    \centering
    \includegraphics[width=\linewidth]{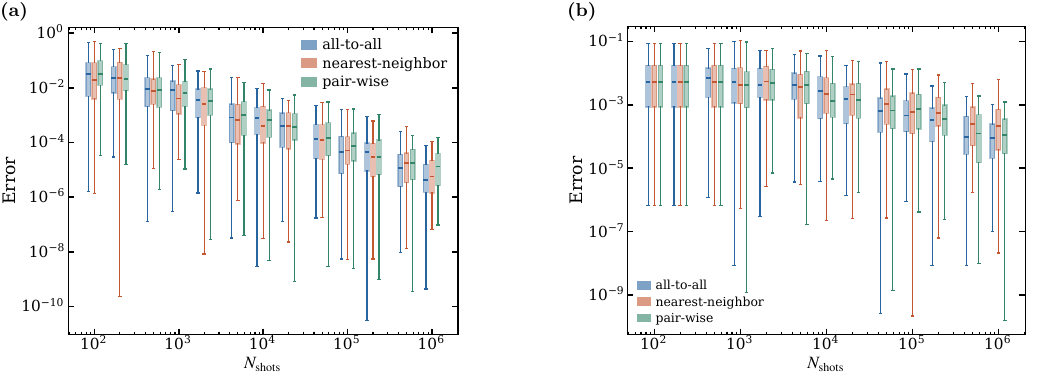}
    \caption{
        Numerical results for expectation value estimation of \textbf{(a)} local observables and \textbf{(b)} global observables for randomly sampled input quantum states. 
        Here the onsite energy $E_i$ is randomly chosen from the interval $[0, 1]$, the transition amplitude $J_{ij}$ is randomly chosen from $[-0.5, 0.5]$, the strength of the coherent driving field $P$ is set to $0.6$, and the onsite interaction strength $\alpha_i$ is randomly chosen from $[0, 0.15]$. 
        The three colors represent different connectivity configurations. 
        The estimation error relative to the true values decreases as $N_\text{shots}$ increases. 
        A comparison of the three methods reveals that denser connectivity configurations exhibit superior estimation performance.
        }
        \label{fig:local_and_global}
\end{figure*}
\begin{figure*}[t]
    \centering
    \includegraphics[width=\linewidth]{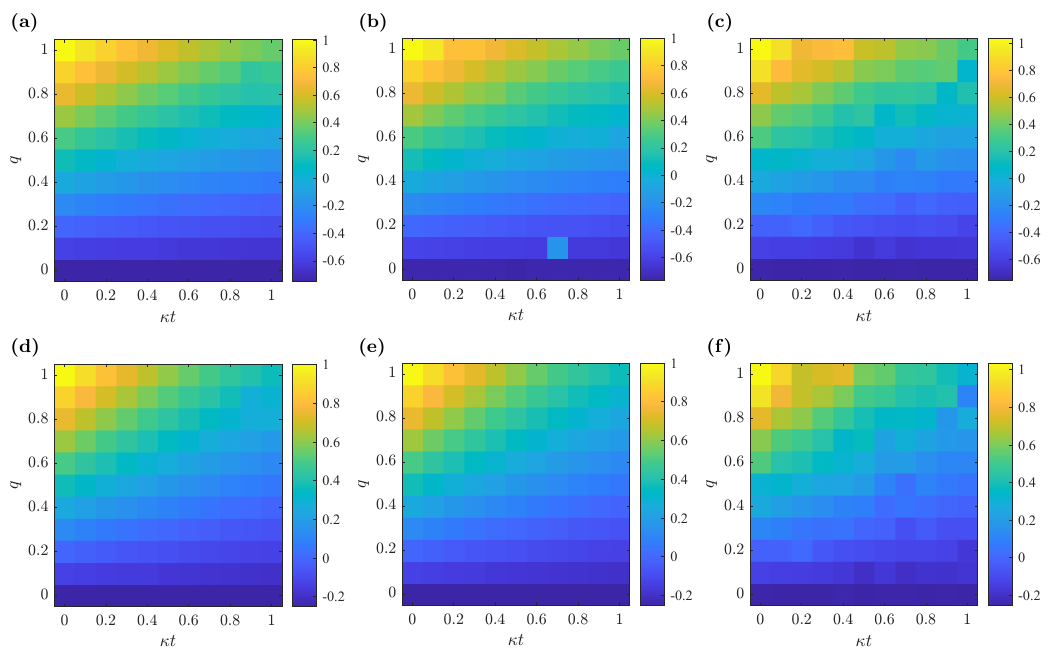}
    \caption{Numerical results for entanglement witness estimation for three-qubit GHZ-type states. 
    Here the onsite energy $E_i$ is randomly chosen from the interval $[0, 1]$, the transition amplitude $J_{ij}$ is randomly chosen from $[-1, 1]$, the strength of the coherent driving field $P$ is set to $0.6$, and the onsite interaction strength $\alpha_i$ is randomly chosen from $[0, 0.15]$. 
    For all-to-all, nearest-neighbor, and pairwise connectivity, $\mathcal{W}_\text{GME}$ is shown in \textbf{(a)}, \textbf{(b)}, and \textbf{(c)}, and $\mathcal{W}_\text{ME}$ is shown in \textbf{(d)}, \textbf{(e)}, and \textbf{(f)}. The witness values decrease as $q$ decreases or $\kappa t$ increases, which indicates the emergence of entanglement sudden death (ESD).}
    \label{fig:entdet}
\end{figure*}

The all-to-all connected reservoir is first considered, meaning that interactions are present between every pair of reservoir nodes. 
The reservoir dynamics are governed by the Hamiltonian 
\begin{equation}
    \label{eq:Hamiltonian_all_to_all}
  \begin{aligned}
    \hat{H} = 
    &\sum_{i,j}J_{ij}\big(\hat{a}_{i}^{\dagger}\hat{a}_{j} + \hat{a}_{j}^{\dagger}\hat{a}_{i}\big)\\
    & - \sum_{i}\mathrm{i}P\sqrt{\gamma_{i}}(\hat{a}_{i}^{\dagger} - \hat{a}_{i})\\
    & + \sum_{i}E_{i}\hat{a}_i^\dagger\hat{a}_i + \sum_{i}\alpha_i\hat{a}_i^\dagger\hat{a}_i^\dagger\hat{a}_i\hat{a}_i\,,
  \end{aligned}
\end{equation}
where $\hat{a}_{i}$ and $\hat{a}_{i}^{\dagger}$ are the annihilation and creation operators of the $i$th mode, respectively, 
$P$ denotes the strength of the coherent driving field, 
$E_i$ is the onsite energy, 
and $\alpha_i$ represents the onsite interaction strength (Kerr-type nonlinearity). 
For comparison, the hopping terms for reservoirs with nearest-neighbor and pairwise connectivity are also presented in Appendix~\ref{appA}. 
These three connectivity configurations primarily modify the internal structure of the reservoir, distinguished by the transition amplitude term $J_{ij}$ in the Hamiltonian. 

For the continuous-variable system considered here, the evolution of the density matrix $\rho$ is governed by the following quantum master equation 

\begin{equation}
    \label{eq:master_equation}
    \begin{aligned}
        \mathrm{i}\hbar\dot{\rho} = 
        &[\hat{H} + F(t)\hat{H}_\mathrm{I}, \rho] + \sum_{j}\frac{\mathrm{i}\gamma_{j}}{2}\mathcal{L}(\hat{a}_{j})\\
        & + \mathrm{i}F(t)\sum_{ij}W^{\mathrm{in}}_{ij}\big([\hat{b}_{i}\rho,\hat{a}_{j}^{\dagger}] + [\hat{a}_{j},\rho\hat{b}_{i}^{\dagger}]\big)\\
        & + F(t)\sum_{i}\frac{\mathrm{i}\eta_i}{2\gamma_{i}}\mathcal{L}(\hat{b}_{i})\,,
    \end{aligned}
\end{equation}
where $\hat{H}_\mathrm{I}=\sum_{i}\omega_i\hat{b}_i^\dagger\hat{b}_i-\sum_{i}\mathrm{i}P\sqrt{\eta_i/\gamma_i}(\hat{b}_i^\dagger-\hat{b}_i)$ represents the Hamiltonian of the input system, which is implemented using a spin system. 
$\mathcal{L}(\hat{x})=2\hat{x}\rho\hat{x}^{\dagger}-\hat{x}^{\dagger}\hat{x}\rho-\rho\hat{x}^{\dagger}\hat{x}$ denotes the Lindblad dissipator associated with the operator $\hat{x}$. 
Here, $\gamma_j$ is the decay rate of the $j$th reservoir mode, 
$W^{\mathrm{in}}_{ij}$ denotes the input coupling weight, 
and ${\eta_i=\sum_{j}(W^{\mathrm{in}}_{ij})^2}$ is set to remove the source photons that have excited the reservoir. 
The four terms on the right-hand side of Eq.~\eqref{eq:master_equation} correspond to the coherent Hamiltonian evolution of the reservoir, the dissipation of the reservoir modes, the cascaded coupling between input modes $\hat{b}_i$ and reservoir modes $\hat{a}_j$, and the decay of the input modes, respectively. 
During the time interval ${t \in [t_1, t_1 + \tau]}$, we set ${F(t) = 1}$ to activate the coupling between the input modes and the reservoir nodes; otherwise, ${F(t) = 0}$. 
Subsequently, the reservoir is measured at time ${t_1 + \tau + t_2}$ and the readout features are the mean occupations ${n_i=\langle\hat{n}_i\rangle}$, where ${\hat{n}_i=\hat{a}_i^{\dagger}\hat{a}_i}$ is the number operator of the reservoir mode $i$.
The measurement results for the total ${N_\text{train} = 50}$ training states form the input data matrix $\mathbf{X}$ in Eq.~\eqref{eq:ridge_regression}. 
After training, the weight vector $\mathbf{W}$ is determined and subsequently evaluated using ${N_\text{test} = 20}$ test states to assess the learning performance.

%%%%%%
\section{Estimation of local and global observables}
\label{sec:Estimation of local and global observables}
Accurate and efficient estimation of quantum state properties is a central task in quantum information science. 
A fundamental task in this domain is to estimate the expectation values of the observables, which provide essential information about the physical properties and the statistical behavior. 
Such estimations are indispensable for applications ranging from quantum metrology and tomography to the verification of quantum circuits and devices.

This section presents an evaluation of the performance of the proposed framework in estimating both local and global observables. 
The analysis of local observables involves one-, two-, and three-qubit random states with corresponding target Pauli observables. 
For global observables, the analysis focuses on two-qubit random states with the fidelity estimation of the Bell state $(|00\rangle + |11\rangle)(\langle00|+\langle11|)/2$. 
The results are shown in Fig.~\ref{fig:local_and_global}, which demonstrates that the continuous-variable quantum reservoir framework effectively completes the estimation of observables across these varied scenarios. 
Meanwhile, connectivity configurations with higher density, characterized by a greater number of nonzero transition amplitudes $J_{ij}$, exhibit lower errors under the same number of measurement settings compared to sparser connectivity configurations, thereby indicating better performance.

\section{Entanglement witnesses}
\label{sec:Entanglement witnesses}
Entanglement is a unique property of quantum mechanics, and its detection is a fundamental task in both theoretical and practical domains. 
Reliable entanglement detection is essential for characterizing quantum resources in quantum communication and computation. 
A widely adopted approach for this purpose is the use of entanglement witnesses. 
An entanglement witness is a Hermitian operator $W$ that has a nonnegative expectation value for all separable states and a negative expectation value for at least one entangled state. 

This section applies the proposed continuous-variable quantum reservoir framework to entanglement detection via the estimation of entanglement witnesses. 
Specifically, the analysis focuses on the phenomenon of entanglement sudden death (ESD), in which initially entangled qubits undergoing decoherence due to environmental noise lose their entanglement completely within a finite time.

A three-qubit Greenberger–Horne–Zeilinger (GHZ)-type state is considered here, defined as 
\begin{equation}
    \rho = \frac{1-q}{8}\mathbb{I} + q\rho_\text{G}\,, 
\end{equation}
where $\rho_\text{G} = (|000\rangle + |111\rangle)(\langle000|+\langle111|)/2$ is the three-qubit GHZ state. 
The dephasing channel is described by the Kraus operators 
\begin{equation}
    \begin{aligned}
        K_0 = \sqrt{1-p}\,\mathbb{I}\,,&\quad
        K_{1,2} = \frac{\sqrt{p}}{2}\bigl(\mathbb{I}\pm \sigma_z\bigr)\,,\\
        \mathcal{E}(\rho) &= \sum_{i=0}^{2} K_i \rho K_i^\dagger\,, 
    \end{aligned}
\end{equation}
where ${p = 1 - \mathrm{e}^{-\kappa t}}$ indicates that the off-diagonal elements of $\rho$ decay by a factor of $\mathrm{e}^{-\kappa t}$. 
Two optimal entanglement witnesses are used to detect genuine multipartite entanglement (GME) and multipartite entanglement (ME), respectively: 
\begin{equation}
    \begin{aligned}
        W_\text{GME} &= \mathbb{I} - 2\rho_\text{G}\,, \\
        W_\text{ME} &= \mathbb{I} - 4\rho_\text{G} + 2\rho_{\text{G}-}\,,
    \end{aligned}
\end{equation}
where ${\rho_{\text{G}-} = (|000\rangle - |111\rangle)(\langle000| - \langle111|)/2}$. 
The primary objective is to evaluate the negatives of the witness expectation values, defined as ${\mathcal{W}_\text{GME}=-\mathrm{Tr}(W_\text{GME}\rho)}$ and ${\mathcal{W}_\text{ME}=-\mathrm{Tr}(W_\text{ME}\rho)}$, respectively. 
These quantities serve as essential indicators for detecting and quantifying entanglement remaining in the quantum state $\rho$. 

The results of the entanglement witness estimation, along with the identification of entanglement sudden death (ESD), are presented in Fig.~\ref{fig:entdet}. 
The decrease of $q$ reflects the disappearance of entanglement in the initial state $\rho$, while the increase of $\kappa t$ corresponds to a longer evolution time of the state through the dephasing channel. 
Both factors contribute to the reduction of the witness expectation value to zero, which shows the emergence of ESD.
The simulation confirms the disappearance of the entanglement by estimating the vanishing $\mathcal{W}$ and demonstrates the capability of the continuous-variable quantum reservoir framework to capture the entanglement of quantum states.

\begin{figure}[t]
    \centering
    \includegraphics[width=\linewidth]{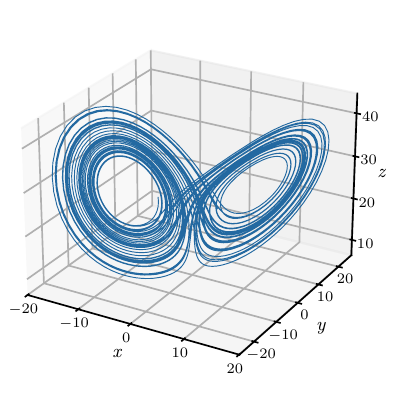}
    \caption{Numerical simulation of the Lorenz-63 model using the fourth-order Runge--Kutta method. The initial values of the model are set to ${x=6}$, ${y=8}$, and ${z=10}$, and the trajectory exhibits the characteristic two-lobed structure of the Lorenz attractor.}
    \label{fig:Lorenz63}
\end{figure}
\begin{figure}[t]
    \centering
    \includegraphics[width=\linewidth]{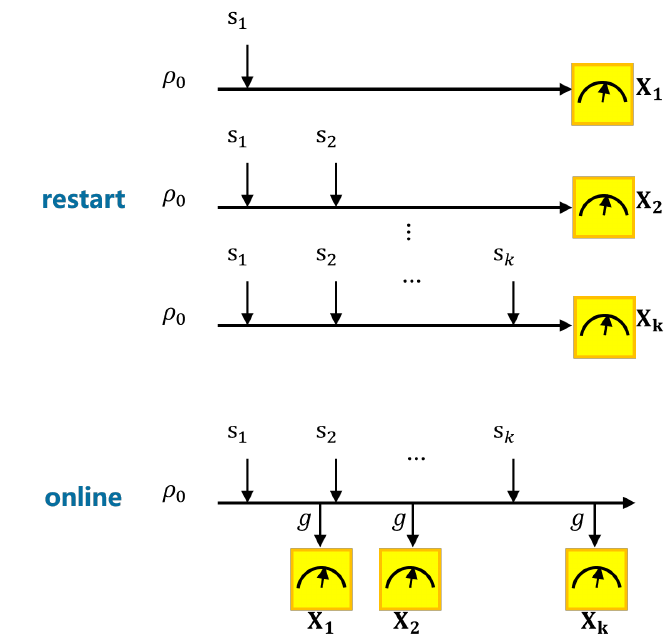}
    \caption{Flowcharts of the restart protocol and the online protocol. The commonly used protocol in time-series prediction tasks is the restart protocol. This protocol requires a resetting of the reservoir to $\rho_0$ after each input of data and evolution until the next input, resulting in a high time complexity. By adopting the online protocol and introducing auxiliary qubits for indirect measurement of strength $g$, it is possible to achieve continuous measurements without the need for restarting, greatly reducing the time complexity.}
    \label{fig:Restart_vs_online_protocol}
\end{figure}
%

%%%%%%
\section{Time-Series Prediction}
\label{sec:Time-Series Prediction}
In this section, we demonstrate the application of the continuous-variable quantum reservoir framework to classical property learning, in which the primary tasks include short-term memory and prediction of classical data sequences. 

Time-series prediction plays a central role in many fields, including speech recognition in machine learning and climate prediction in meteorology. 
However, predicting time series generated by chaotic dynamics widely present in nature is quite challenging.

The Lorenz attractor, a set of chaotic solutions to the Lorenz system, first studied by the mathematician and meteorologist Edward Lorenz, serves as the benchmark for this study. 
As a simplified mathematical model for atmospheric convection, the system is described by the following differential equations: 
\begin{equation}
    \begin{cases}
        \frac{\mathrm{d}x}{\mathrm{d}t} = \lambda(y - x)\,,\\
        \frac{\mathrm{d}y}{\mathrm{d}t} = x(\mu - z) - y\,,\\
        \frac{\mathrm{d}z}{\mathrm{d}t} = xy -\beta z\,,
    \end{cases}
\end{equation}
where the parameters are typically set to $\lambda=10$, $\mu=28$, and $\beta=\frac{8}{3}$. 
The numerical simulation of this model, performed via the fourth-order Runge--Kutta method, is illustrated in Fig.~\ref{fig:Lorenz63}.

The dataset consists of $1000$ time steps of the Lorenz attractor coordinates ${\mathbf{s}^{(k)} = \{x^{(k)}, y^{(k)}, z^{(k)}\}}$ with normalization. 
Before the data processing, the first 20 data points are discarded as a washout period to eliminate transient effects. 
The remaining data are partitioned, with $70\%$ allocated for training and $30\%$ reserved for testing. 
Each data point is then encoded in a quantum state 
\begin{equation}
    \rho^{(k)} = \frac{1}{2}\bigl(\mathbb{I} + x^{(k)}\sigma_x + y^{(k)}\sigma_y + z^{(k)}\sigma_z\bigr)\,. 
\end{equation}
The state injection process, which maps the classical data into the reservoir, follows the cascaded coupling operation in Eq.~\eqref{eq:master_equation}, where the input subsystem associated with $\hat{b}$ is initialized in the state $\rho^{(k)}$. 
Unlike in the quantum property learning considered above, the evolution of the reservoir is not only processed for each data point, but also for all the data points before the current one, as the time-series prediction task requires the reservoir to learn the temporal correlation between data points. 
However, this brings the problem of state collapse after measurement, which is a fundamental issue in quantum mechanics. 
The restart protocol is the most straightforward solution to this problem, which restarts the entire process of input encoding, quantum evolution, and measurement for every data point. 
In contrast to tasks in quantum property learning, time-series prediction requires a significantly larger volume of input data, which makes it necessary to consider the time complexity associated with both the input and the measurement protocols.

\begin{figure}[t]
    \centering
    \includegraphics[width=\linewidth]{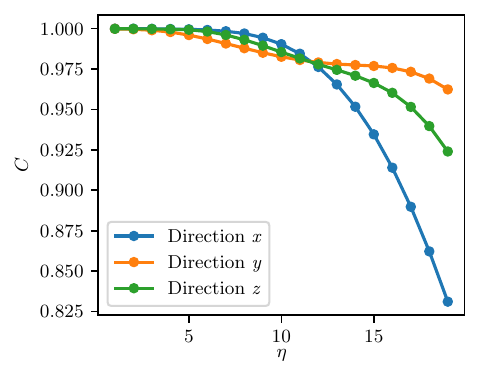}
    \caption{The result of time-series prediction via an all-to-all connected reservoir, where the capacity $C$ is used to evaluate the effect of the framework, and $\eta$ is the prediction horizon. The capacity decreases with the increase of $\eta$, and tasks can be considered well completed when $\eta \leq 10$.
    Here the onsite energy $E_i$ is randomly chosen from the interval $[0, 1]$, the transition amplitude $J_{ij}$ is randomly chosen from $[-0.5, 0.5]$, the strength of the coherent driving field $P$ is set to $0.6$, and the onsite interaction strength $\alpha_i$ is randomly chosen from $[0, 0.15]$. 
    }
    \label{fig:alltoall_tsp}
\end{figure}
Although the restart protocol avoids the fundamental issue of state collapse following quantum measurement, it brings a polynomial increase in time complexity. 
To improve efficiency, several alternative protocols have been proposed, including the rewind protocol and the feedback protocol. 
This study adopts the online protocol, which introduces auxiliary qubits to enable weak measurements~\cite{Mujal2023, monomi2025}. 
The comparison between the restart and online protocols is illustrated in Fig.~\ref{fig:Restart_vs_online_protocol}. 
By continuously extracting information from the evolving quantum state without a complete collapse, this protocol eliminates the need for repeated restarts and thereby achieves a significant reduction in time complexity. 

\begin{figure}[t]
    \centering
    \includegraphics[width=\linewidth]{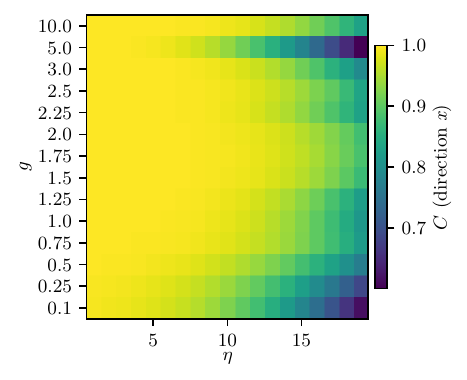}
    \caption{Numerical results of the time-series prediction task with the online protocol. The figure shows the capacity $C$ as a function of the prediction horizon $\eta$ under the online protocol. Here the measurement strength $g$ is set from 0.1 to 10. Larger $g$ values correspond to measurements that are closer to projective measurements, while smaller $g$ values correspond to weaker measurements and extract less information from the reservoir, resulting in a decrease in predictive ability. }
    \label{fig:alltoall_tsp_g}
\end{figure}

The performance of the framework is evaluated using the capacity metric, defined as  
\begin{equation}
    C = \frac{\mathrm{cov}^{2}(X_\text{pred},X_\text{real})}{\mathrm{var}(X_\text{pred})\mathrm{var}(X_\text{real})}\,,
\end{equation}
where $\mathrm{cov}(X_\text{pred},X_\text{real})$ denotes the covariance between the predicted and target time series $X_\text{pred}$ and $X_\text{real}$. 
Equivalent metrics are also calculated for the $y$ and $z$ directions. 
For the restart protocol, the results of numerical simulation are shown in Fig.~\ref{fig:alltoall_tsp}. 
The capacity of time-series prediction decreases as the prediction horizon $\eta$ increases, and when $\eta \leq 10$, the framework performs well. 
For the online protocol, the results are shown in Fig.~\ref{fig:alltoall_tsp_g}. 
When the measurement strength $g$ is close to $0$, weak measurements extract little information from the reservoir, and the capacity rapidly decreases as the prediction horizon $\eta$ increases. 
However, when $g$ is too large, the measurement approaches strong measurement, but the lack of restart will cause the collapse of the state in the measurement to destroy the information in the reservoir, which also leads to a decrease in capacity. 
Furthermore, when $g$ approaches $2$, the online protocol shows optimal performance. 

%

%%%%%%
\section{Summary}
\label{sec:Summary}
In this work, we have established a continuous-variable quantum reservoir computing framework for efficient property learning, leveraging the inherent nonlinear dynamics of continuous-variable quantum systems. 
By exploiting various internal connectivity configurations within the reservoir, we have demonstrated that the proposed framework can accurately learn quantum properties such as fidelity, expectation values of local and global observables, and entanglement witnesses. 
By comparing different connectivity configurations, we find that all-to-all connectivity generally yields the best performance, while sparser architectures can still retain good learning capability. 
These results indicate that reservoir connectivity plays an important role in determining the expressive power of the reservoir features. 
Furthermore, the proposed framework achieves competitive performance in chaotic time-series prediction. 
This demonstrates that the continuous-variable reservoir can support both quantum property learning and classical temporal information processing within a common architecture. 

For future research, experimental implementations on photonic or superconducting quantum platforms can be considered, where continuous-variable operations are naturally supported~\cite{Paparelle2026, Nokkala_2021}. 
Theoretical extensions to different reservoir protocols or measurement strategies have been explored in previous studies and have a great impact on the characterization capability and efficiency of the reservoir.
A critical direction for future research involves systematically investigating the impact of the Fock basis truncation number on the performance of the continuous-variable quantum reservoir. 
The choice of the maximum truncation dimension provides a finite-dimensional approximation of an otherwise infinite-dimensional Hilbert space, thereby influencing both the information extraction capacity and the practical efficiency of the framework.
Nevertheless, the universality of the protocol for a wider range of tasks remains to be further explored.

%%%%%%
\acknowledgments
This work was supported by the National Natural Science Foundation of China (Grants No.~92265115 and No.~12175014) and the National Key R\&D Program of China (Grant No.~2022YFA1404900).
S.G. acknowledges the support from the National Natural Science Foundation of China (Grant No.~12274034), Quantum Science and Technology-National Science and Technology Major Project (No.~2023ZD0300300), and Shenzhen Specially Appointed Positions (No.~2026TC0047).

%%%%%%
\appendix
\section{Hopping terms of the nearest-neighbor and pairwise connectivity}
\label{appA}
In the main text, we have provided the Hamiltonian for all-to-all connectivity in Eq.~\eqref{eq:Hamiltonian_all_to_all}. 
Here, the hopping term of the Hamiltonian for nearest-neighbor connectivity is given by 
\begin{equation}
    \label{eq:Hamiltonian_nearest_neighbor}
    \begin{aligned}
    \hat{H}_\mathrm{hopping} 
    &= \sum_{\langle i,j \rangle} J_{ij} \left( \hat{a}_{i}^{\dagger} \hat{a}_{j} + \hat{a}_{j}^{\dagger} \hat{a}_{i} \right)\\
    &= \sum_{r=1}^{m-1} \sum_{c=1}^{n} J_{r,c;\,r+1,c} \left( \hat{a}_{r,c}^{\dagger} \hat{a}_{r+1,c} + \hat{a}_{r+1,c}^{\dagger} \hat{a}_{r,c} \right)\\
    &\quad + \sum_{r=1}^{m} \sum_{c=1}^{n-1} J_{r,c;\,r,c+1} \left( \hat{a}_{r,c}^{\dagger} \hat{a}_{r,c+1} + \hat{a}_{r,c+1}^{\dagger} \hat{a}_{r,c} \right)\!,
    \end{aligned}
\end{equation}
where $r$ and $c$ index the rows and columns, respectively. 
For an ${m\times n}$ grid with ${N=mn}$ nodes, we label the hopping amplitudes as $J_{r,c;\,r+1,c}$ and $J_{r,c;\,r,c+1}$, with the index ranges determined by the boundary conditions. 
In our simulations, we set ${n=2}$, corresponding to a two-column grid.

The hopping term of the Hamiltonian for pairwise connectivity is given by 
\begin{equation}
    \label{eq:Hamiltonian_pair_wise_1}
    \begin{aligned}
    \hat{H}_\text{hopping} = 
    &\sum_{\langle i,j \rangle} J_{ij} \left( \hat{a}_{i}^{\dagger} \hat{a}_{j} + \hat{a}_{j}^{\dagger} \hat{a}_{i} \right)\!,\\
    \end{aligned}
\end{equation}
where $\sum_{\langle i,j \rangle}$ denotes a sum over paired nodes, in which
\begin{equation}
    \label{eq:Hamiltonian_pair_wise_2}
    \begin{aligned}
    j &= i + \frac{N}{2}, \quad \text{for } i \leq \frac{N}{2}\,; \\
    j &= i - \frac{N}{2}, \quad \text{for } i > \frac{N}{2}\,.
    \end{aligned}
\end{equation}

%%%%%%
%\bibliography{CVQRP}


\end{document}